\pdfoutput=1
\documentclass[11pt]{article}
\usepackage[final]{acl}
\usepackage{times}
\usepackage{latexsym}
\usepackage[T1]{fontenc}
\usepackage[utf8]{inputenc}
\usepackage{microtype}
\usepackage{courier}
\usepackage{graphicx}
\usepackage{booktabs}
\usepackage{amsmath}
\usepackage{amssymb}
\usepackage{multirow}
\usepackage{xspace}
\usepackage{float}
\usepackage{enumitem}

\floatstyle{ruled}
\newfloat{algorithm}{t}{loa}
\floatname{algorithm}{Algorithm}

\title{GraphReduce: Coverage-Preserving LLM Aggregation for E-commerce Review Insights}

\author{Hao Jiang \\
  Nanyang Technological University \\
  \texttt{jianghao907@gmail.com} \\\And
  Xin Li \\
  Nanyang Technological University \\
  \texttt{xin019@e.ntu.edu.sg} \\\AND
  Yichi Zhang \\
  Independent Researcher \\
  \texttt{yichizhang0926@gmail.com} \\\And
  Weisi Lin\thanks{Corresponding author} \\
  Nanyang Technological University \\
  \texttt{WSLin@ntu.edu.sg}
}

\newcommand{\graphreduce}{\textsc{GraphReduce}\xspace}
\newcommand{\projhead}{\textsc{ProjHead}\xspace}

\begin{document}
\maketitle

\begin{abstract}
In e-commerce, product detail pages (PDPs) often contain hundreds or
thousands of customer reviews, yet the interface can surface only a small
set of concise and reliable insights.  A useful review aggregation system
must therefore abstract recurring themes while preserving which reviews
support each insight.  We study this problem as structured review-insight
mining: review-level tuples are first extracted and then aggregated into
ranked product-level insight clusters with explicit member traceability.
We propose \graphreduce, a coverage-preserving framework for product-scale
review insight aggregation.  It combines a contrastively trained projection
layer over frozen sentence embeddings, graph-based clustering on local
neighborhood structure, and an LLM reducer/ranker for naming and ordering
canonical clusters.  By keeping membership accounting outside the generative
step, \graphreduce preserves complete tuple coverage and avoids a common
failure mode of direct LLM summarization: producing plausible high-level
themes while silently dropping long-tail evidence.
Across three product-category benchmarks, \graphreduce improves recovery of
gold insight clusters over strong lossless embedding-based baselines while
maintaining comparable ranking quality.  We further show that flat LLM and
topic-modeling baselines can appear competitive under ranking metrics despite
omitting substantial input evidence, and that an anti-copy reinforcement
objective improves the quality of upstream tuple extraction.  These results
highlight the importance of coverage-aware aggregation for faithful review
insight mining in e-commerce settings.
\end{abstract}

\begin{figure}[t]
  \centering
  \includegraphics[width=0.95\linewidth]{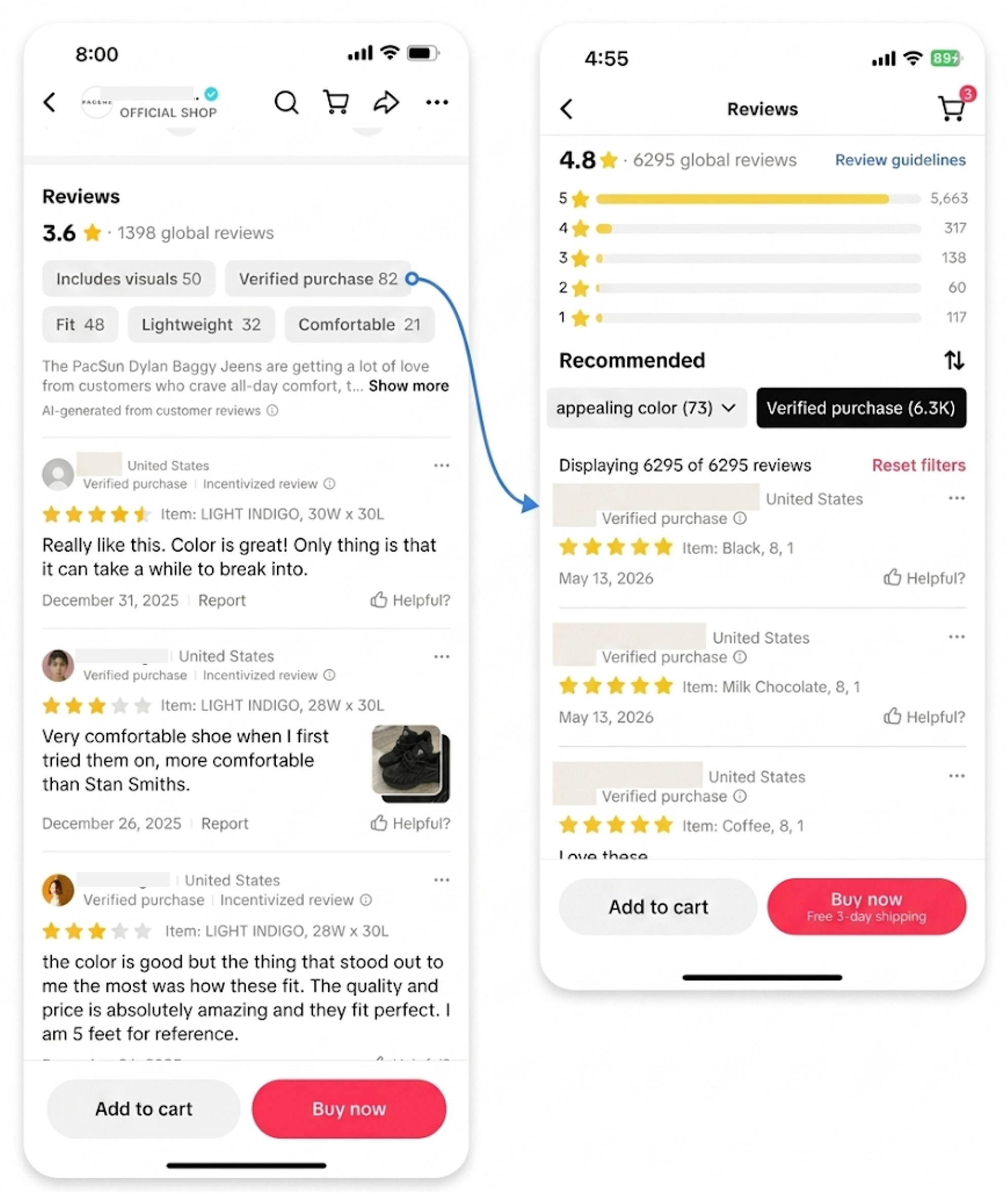}
  \caption{Review insights on a product detail page.  A shopper-facing
  panel has room for only a handful of short insight labels (here
  \textit{Fit}, \textit{Lightweight}, \textit{Comfortable}), each of which
  should stay linked to the reviews that support it.  The screenshots are a
  visual illustration of the task only; they are not part of the
  experimental setup, and all experiments in this paper use the public
  Amazon Reviews corpus \citep{hou2026bridging}.}
  \label{fig:teaser}
\end{figure}

\section{Introduction}

Product review summarization has increasingly moved beyond short
free-form summaries toward more structured forms of opinion aggregation,
including aspect-guided summaries \citep{boytsov2025end},
aspect-controllable opinion summaries \citep{amplayo2021aspect},
learned review selection \citep{jiang2023large},
synthetic-data pipelines for e-commerce opinions
\citep{siledar2023synthesize}, and facet-based faithful summaries
\citep{wang2025inducing}.  These methods address a central question:
\emph{what should a summary say?}  In e-commerce product detail pages
(PDPs), however, a deployed review insight system must also answer a
second question: \emph{which reviews support each displayed insight?}
Without explicit member traceability, a system may generate fluent and
useful-looking themes while silently ignoring long-tail evidence needed
for user trust, analytics, and auditability.  Figure~\ref{fig:teaser}
illustrates the display budget that makes this trade-off concrete: only a
few short insight labels fit on the page, so aggregation must decide what
to show without losing track of what supports it.

We study this setting as \emph{structured review-insight mining}, a
two-stage problem.  In the first stage, each review is converted into one
or more structured tuples, each consisting of an abstracted insight, an
aspect, a sentiment label, a language tag, and the supporting review span.
In the second stage, tuples are grouped by product and aggregated into a
ranked list of canonical product-level insight clusters.  Each output
cluster has a human-readable description and a complete set of member
tuple ids, linking the displayed insight back to the evidence that
supports it.
This explicit coverage requirement changes the nature of the task.  A
method that only emits salient head themes can score well under
ranking-oriented metrics such as NDCG, while discarding the long-tail
evidence needed for downstream analysis, verification, and auditability.

We propose \graphreduce, a coverage-preserving aggregation framework for
product-scale review insights.  \graphreduce first maps tuple
representations into a product-cluster-aware space using a lightweight
contrastive projection over frozen sentence embeddings.  It then
constructs local-neighborhood graphs, applies spectral clustering, and
uses an LLM reducer/ranker to name and order the resulting canonical
clusters.  Crucially, semantic generation is separated from membership
accounting: the LLM produces cluster labels and rankings, while tuple
membership is propagated deterministically through the aggregation
pipeline.  As a result, every input tuple remains assigned to exactly one
output cluster.

This formulation differs from subset-based opinion summarization
\citep{jiang2023large,bravzinskas2021learning}, which first selects a
small set of representative reviews and then summarizes them.  Our goal
is not to summarize a chosen subset, but to aggregate all extracted
evidence into a compact set of traceable product insights.  This
distinction is especially important for long-context LLM aggregation:
direct prompting can often produce plausible high-level themes, but as
the number of tuples grows, it may omit substantial portions of the input
without an explicit failure signal.

Our contributions are threefold:
\begin{enumerate}[itemsep=1pt,topsep=2pt]
\item \textbf{Task and benchmark.} We formulate product review insight
mining as ranked clustering with explicit member-id coverage, and
evaluate systems using ranking quality, cluster recovery, coverage, and
duplicate assignment metrics across three e-commerce product categories.

\item \textbf{Method.} We introduce \graphreduce, a
projection-plus-graph-clustering-plus-LLM aggregation pipeline that
preserves member coverage by construction while producing canonical
ranked insight clusters.

\item \textbf{Findings.} Across three category benchmarks, \graphreduce
recovers gold insight clusters more effectively than strong lossless
embedding-based baselines while maintaining comparable ranking quality.
We also show that flat LLM and topic-modeling baselines can appear
competitive under ranking metrics despite dropping input evidence, and
that anti-copy reinforcement learning improves the upstream tuple
extractor.
\end{enumerate}

\section{Related Work}

\paragraph{Opinion and product review summarization.}
Opinion summarization has moved from free-form summaries toward
structured and controllable representations of user opinions, including
aspect-controllable summarization \citep{amplayo2021aspect}, review and
subset selection \citep{jiang2023large}, synthetic e-commerce data
\citep{siledar2023synthesize}, LLM-based facet induction
\citep{wang2025inducing}, extractive aspect-based summarization
\citep{gunel2023strum}, latent-facet discovery
\citep{lakkaraju2011exploiting}, and industrial aspect-guided review
summarization \citep{boytsov2025end,soltan2022hybrid}.  These methods
mainly address what a summary should contain and how it should be
expressed.  Our setting adds evidence accounting: each displayed insight
must remain linked to its supporting review-level evidence.  We therefore
aggregate extracted evidence into ranked canonical clusters with explicit
member assignments, rather than producing only a free-form summary or a
selected review subset.

\paragraph{Aspect-based sentiment analysis and tuple extraction.}
Aspect-based sentiment analysis identifies opinion targets and sentiment
in reviews \citep{pavlopoulos2014aspect,tang2016effective,chen2017recurrent,xue2018aspect}.
Our upstream extractor extends this setup with tuples containing an
abstracted insight phrase, aspect, sentiment label, language tag, and
verbatim evidence span.  The span grounds the tuple, while the insight
should abstract the sentiment-bearing content.  This creates a copying
failure mode, where a model satisfies grounding by reusing the evidence
span as the insight.  We use DPO \citep{rafailov2023direct} and GRPO
\citep{shao2024deepseekmath} to improve abstraction, but the main focus
of this paper is aggregation over fixed extracted tuples.

\paragraph{Long-context LLMs and evidence coverage.}
Long-context LLMs allow many review tuples to be placed in one prompt,
but context length does not ensure faithful or complete source use
\citep{laban2024summary,liu2024lost,bai2024longbench,kim2024fables}.
In review insight aggregation, a model may generate plausible high-level
themes and strong rankings while omitting less frequent evidence.  We
therefore separate ranking quality from evidence accounting, reporting
NDCG and cluster recovery alongside tuple coverage and duplicate
assignments.

\paragraph{Contrastive embeddings and graph-based clustering.}
Sentence encoders such as SimCSE \citep{gao2021simcse} and BGE
\citep{xiao2024c} provide strong semantic spaces, while contrastive
learning adapts embeddings to task-specific similarity
\citep{wang2022text}.  Because generic similarity may not match
product-level insight boundaries, we learn a lightweight projection over
a frozen encoder and apply spectral clustering over local-neighborhood
graphs.  Unlike recent LLM-guided hierarchical or graph-based clustering
work \citep{pattnaik2024improving,ashkenazi2025d2cs}, our setting
requires canonical descriptions and rankings while assigning every tuple
id exactly once.

\section{Method: \graphreduce}
\label{sec:step2}

\begin{figure*}[t]
\centering
\includegraphics[width=0.98\textwidth]{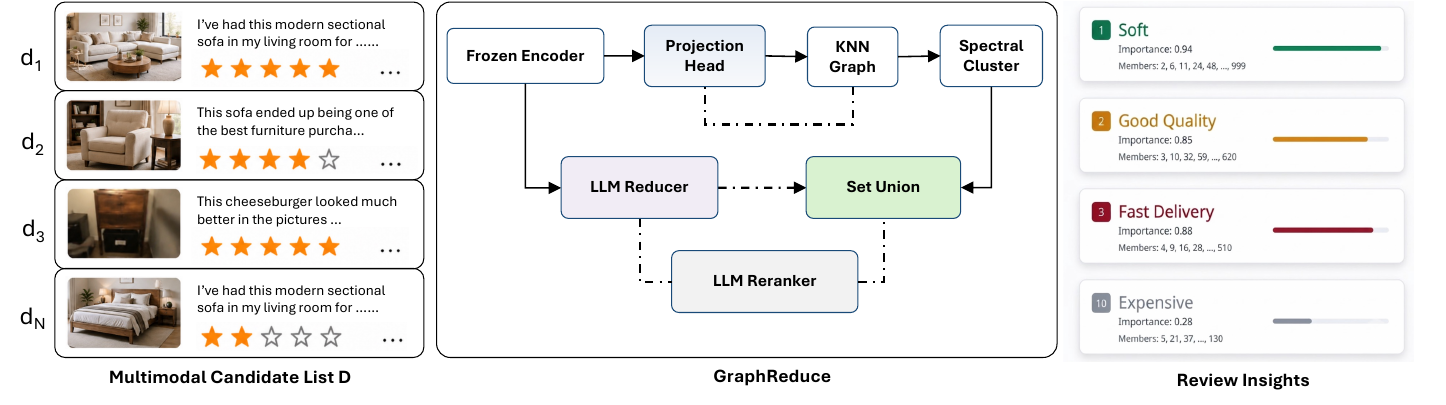}
\caption{Review tuples are projected into a
cluster-aware embedding space and partitioned by local graph clustering.
LLMs name and rank the final insight clusters, while member ids are
propagated outside the model by deterministic set union to preserve full
evidence coverage.}
\label{fig:method}
\end{figure*}

Figure~\ref{fig:method} summarizes the \graphreduce aggregation pipeline.
The key design principle is to separate semantic abstraction from exact
membership accounting: language models describe and rank clusters, while
tuple assignments are maintained by graph clustering and deterministic
set union.

\subsection{The \graphreduce\ inference pipeline}

Given the $N$ extracted tuples for a product and a target of $K$ output
insights, \graphreduce proceeds hierarchically.  Each tuple is encoded
with a frozen sentence encoder and mapped through a lightweight
projection head into a product-cluster-aware representation space.  At
each aggregation level, \graphreduce constructs a $k$-nearest-neighbor
graph over the current pool and applies spectral clustering
\citep{ng2001spectral} to obtain a hard partition.  The number of clusters is chosen so that each reducer
call receives a bounded-size group, while the pool is gradually reduced
toward the target output size.

For each cluster, an LLM reducer generates a canonical phrase describing
the shared insight.  The reducer output replaces the original items in
the next-level pool, together with the cluster centroid and the union of
all member ids contained in the cluster.  This process repeats until the
pool contains at most $K$ items.  The same LLM is then prompted to rank
the final candidates and assign importance scores.

Because each intermediate clustering step returns a partition, and
because parent member sets are computed by deterministic union, every
input tuple remains assigned to exactly one final cluster.  The coverage
guarantee therefore applies to membership accounting over the extracted
tuple inventory; it does not depend on the LLM reproducing row ids or
maintaining global state in text.

Algorithm~\ref{alg:graphreduce} states the procedure.
A direct LLM aggregation prompt must jointly decide which insights are
salient, generate their descriptions, and return the exact set of member
ids for each cluster.  \graphreduce decomposes these roles.  The LLM is
used where linguistic abstraction is needed, while exact membership is
computed outside the model as a graph operation.  This makes cluster
assignments auditable before language generation and isolates the effect
of the learned projection on the geometry used by the graph partitioner.

The number of LLM calls grows with the number of bounded reducer groups,
rather than relying on a single long-context prompt:
\[
1 + \sum_{\ell=0}^{L-1}
\max\left(K,\left\lceil\frac{N}{B^{\ell+1}}\right\rceil\right),
\]
where the final $1$ corresponds to the ranking prompt, $B$ is the maximum
reducer group size, and $L$ is the number of aggregation levels.

\begin{algorithm}[t]
\caption{\graphreduce inference.  Member-id sets are propagated by
deterministic union outside the LLM.}
\label{alg:graphreduce}
\small
\setlength{\tabcolsep}{3pt}
\begin{tabular}{@{}r p{0.84\columnwidth}@{}}
\textbf{Input} & tuples $T=\{t_i\}_{i=1}^N$; target size $K$; group size
$B$; projection $\phi$; reducer/ranker $\pi_\theta$; embedder
$\mathrm{Emb}$ \\
\textbf{Output} & ranked clusters with complete member-id assignments \\
1 & $x_i \gets \mathrm{Emb}(t_i)$; $z_i \gets \phi(x_i)$ for all $t_i$ \\
2 & $\mathit{pool} \gets
\{(t_i,z_i,\{\texttt{row\_id}_i\})\}_{i=1}^N$ \\
3 & \textbf{while} $|\mathit{pool}| > K$ \textbf{do} \\
4 & \quad $K' \gets \max(K,\lceil |\mathit{pool}|/B\rceil)$ \\
5 & \quad $\{C_j\}_{j=1}^{K'} \gets
\textsc{SpectralKNN}(\{z\}, K')$ \\
6 & \quad $p_j \gets \pi_\theta(C_j \rightarrow \textsc{Name})$
for each $C_j$ \\
7 & \quad $R_j \gets \bigcup_{u\in C_j} R_u$;
$\bar z_j \gets |C_j|^{-1}\sum_{u\in C_j} z_u$ \\
8 & \quad $\mathit{pool} \gets \{(p_j,\bar z_j,R_j)\}_{j=1}^{K'}$ \\
9 & \textbf{end while} \\
10 & $(\mathit{top}_K,\mathit{scores}) \gets
\pi_\theta(\mathit{pool}\rightarrow \textsc{Rank}, K)$ \\
11 & \textbf{return} $(\mathit{top}_K,\mathit{scores},\{R_j\})$ \\
\end{tabular}
\end{algorithm}

\subsection{Training the projection head}
\label{sec:projhead}

Generic sentence embeddings provide a useful starting point for tuple
similarity, but their neighborhood structure is not always aligned with
product-level insight clusters.  Tuples that mention the same product
component may be close in the embedding space even when they describe
different issues, while lexically different phrases may express the same
underlying concern.  We therefore learn a lightweight projection head
over a frozen sentence encoder to adapt tuple representations to the
cluster boundaries observed within products (Appendix~\ref{app:projhead}).

The projection head \projhead is trained with an InfoNCE objective
\citep{oord2018representation}.  For
each training product, anchors and positives are sampled from the same
gold insight cluster.  Hard negatives are sampled from other clusters of
the same product, and easy negatives from other products.  Product-local
hard negatives force the projection to distinguish semantically adjacent
but operationally different issues in the same product context.  The
base encoder remains frozen, so the learned component only reshapes the
embedding space used by the downstream graph partitioner.  In our
implementation, we use BGE-small-en-v1.5 and a 384$\to$256$\to$128 MLP
projection head.

The product-level gold clusters used for projection training are
constructed from embedding-based candidate clusters, teacher-LLM
validation and renaming, and LLM-based importance ranking
(Appendix~\ref{app:gold}).  Test products are excluded from both
projection-head training and reducer fine-tuning.

\subsection{K-way reducer supervision}
\label{sec:kway-sft}

The reducer converts a group of tuples or intermediate clusters into
canonical insight descriptions.  A reducer trained only on single-cluster
cleanup examples can name coherent groups, but it does not learn what to
do when a reducer call receives a mixed group.  This mismatch is
problematic in hierarchical aggregation, where early groups may contain
several related themes and require controlled splitting rather than a
single over-general label.

We therefore construct $K$-way reducer supervision from training
products.  For each example, we sample several gold clusters from the
same product, draw a bounded number of tuples from their union, shuffle
the inputs, and train the reducer to recover the corresponding partition
and canonical cluster names.  This matches the reducer's inference-time
role: a call may receive either a coherent cluster that should be
summarized as one insight, or a mixed group that should be separated into
multiple canonical insights.  In our experiments, each synthetic reducer
example samples $k_{\text{in}}\in\{2,3,5,7,10\}$ gold clusters and at
most 200 tuples (Appendix~\ref{app:kway}).

The same LLM checkpoint is used for local naming and final ranking.  At
the final stage, each candidate already carries a deterministic member
set, so the ranker assigns an ordering and importance scores without
modifying membership assignments.

\section{Experiments}
\label{sec:experiments}

We evaluate \graphreduce on three held-out product-category benchmarks
built from Amazon product reviews \citep{hou2026bridging}:
Software, Fashion, and Baby.  Each benchmark contains 100 products with
product-level gold insight clusters and importance rankings.  All test
products are excluded from both projection-head training and reducer
fine-tuning.

\subsection{Baselines and metrics}

We compare \graphreduce against four baselines that represent different
trade-offs between semantic abstraction and evidence accounting.

\begin{itemize}[itemsep=1pt,topsep=2pt]
\item \textbf{flat\_llm}: a single LLM call over the tuples of a product,
prompted to produce ranked insight clusters and member ids directly.  To
keep this to one call we randomly subsample to at most 400 tuples; the
bound is inactive for Software and Baby and binds on 16 of 100 Fashion
products.

\item \textbf{BERTopic} \citep{grootendorst2022bertopic}: a topic-modeling
pipeline using UMAP \citep{mcinnes2018umap}, HDBSCAN
\citep{campello2013density}, and c-TF-IDF naming over the same frozen
BGE embeddings.  HDBSCAN outliers are treated as unassigned.

\item \textbf{hier\_agglom (BGE raw)}: a lossless hierarchical aggregation
pipeline with the same LLM naming and ranking steps as \graphreduce, but
using raw frozen BGE embeddings without the learned projection head.

\item \textbf{embed\_cluster}: deterministic embedding clustering with a
modal raw phrase used as the cluster name, without LLM-based naming.
\end{itemize}

We report four complementary metrics.  \textbf{Recall@10} measures the
fraction of gold top-10 insight clusters recovered by the predicted
top-10 list.  \textbf{Precision@10} measures the fraction of predicted
top-10 clusters that match a gold cluster.  \textbf{NDCG@10} evaluates
the ordering of matched predicted clusters using the gold importance
ranking as relevance.  Predicted and gold cluster names are matched
one-to-one using a phrase-token Jaccard rule; duplicate aliases do not
receive repeated credit.

Because ranking metrics do not measure whether the input evidence has
been fully accounted for, we also report \textbf{coverage} and
\textbf{duplicate assignments}.  Coverage is the fraction of input tuple
ids that appear in at least one predicted top-10 cluster, and duplicate
assignments count tuple ids that appear in more than one predicted
cluster.  These metrics separate two questions that are often conflated:
whether a system names the most important insights, and whether it
preserves the structured evidence inventory supporting those insights.
Appendix~\ref{app:protocol} gives the full matching and split protocol,
and Appendix~\ref{app:discussion} discusses why the projection helps.

\begin{table*}[t]
\centering\small
\resizebox{\textwidth}{!}{%
\begin{tabular}{llrrrrrr}
\toprule
Category & Strategy & recall@10 & prec@10 & NDCG@10 & \textbf{coverage} & \textbf{dup} & calls \\
\midrule
\multirow{4}{*}{Software ($N\le297$)}
        & flat\_llm                   & 0.532 & 0.573 & 0.619 & 0.942\,(--5.8\%) & 107 & 1.0 \\
        & BERTopic                    & 0.471 & 0.723 & 0.599 & 0.883\,(--11.7\%) & 0 & 0.0 \\
        & hier\_agglom (BGE raw)      & 0.575 & 0.520 & 0.648 & \textbf{1.000} & 0 & 10.0 \\
        & \textbf{\graphreduce}       & \textbf{0.609} & 0.551 & \textbf{0.667} & \textbf{1.000} & \textbf{0} & 11.0 \\
\midrule
\multirow{4}{*}{Fashion ($N\le497$)}
        & flat\_llm                   & 0.516 & 0.517 & 0.602 & 0.872\,(--12.8\%) & 88 & 1.0 \\
        & BERTopic                    & 0.562 & 0.562 & \textbf{0.631} & 0.601\,(--39.9\%) & 0 & 0.0 \\
        & hier\_agglom (BGE raw)      & 0.502 & 0.502 & 0.561 & \textbf{1.000} & 0 & 10.0 \\
        & \textbf{\graphreduce}       & 0.536 & 0.536 & 0.581 & \textbf{1.000} & \textbf{0} & 11.0 \\
\midrule
\multirow{4}{*}{Baby ($N\le165$)}
        & flat\_llm                   & 0.618 & 0.539 & \textbf{0.676} & 0.951\,(--4.9\%) & 51 & 1.0 \\
        & BERTopic                    & 0.430 & \textbf{0.792} & 0.575 & 0.879\,(--12.1\%) & 0 & 0.0 \\
        & hier\_agglom (BGE raw)      & 0.618 & 0.465 & 0.652 & \textbf{1.000} & 0 & 10.0 \\
        & \textbf{\graphreduce}       & \textbf{0.674} & 0.508 & 0.669 & \textbf{1.000} & \textbf{0} & 10.6 \\
\bottomrule
\end{tabular}
}
\caption{Stage-2 results on fixed 100-product held-out benchmarks.
Coverage is the fraction of input tuple ids assigned to predicted
top-10 clusters; \textbf{dup} counts tuple ids assigned to multiple
clusters.  \textbf{calls} counts reducer calls only; every LLM-based
method issues one further ranking call.  \emph{Rows are not
input-controlled}: \graphreduce and BERTopic consume the union of a
product's gold-cluster member ids, while flat\_llm and hier\_agglom
additionally receive the tuples that gold assigns to no cluster
(Appendix~\ref{app:protocol}).  Cross-method differences should
therefore not be read as an effect of the projection head; see
Table~\ref{tab:step2-ablation} for the input-controlled comparison.}

\label{tab:step2-main}
\end{table*}

\subsection{Main results}

Table~\ref{tab:step2-main} shows the main Stage-2 aggregation results.
Among methods with complete member coverage, \graphreduce obtains the
highest recall@10 in all three categories: 0.609 on Software, 0.536 on
Fashion, and 0.674 on Baby, against 0.575, 0.502 and 0.618 for
hier\_agglom with raw BGE embeddings.  \graphreduce also preserves
100\% coverage of its input inventory and produces no duplicate member
assignments.

These rows are not an input-controlled comparison, and we do not read
them as isolating the projection head.  The two evaluation harnesses
build a product's tuple inventory differently: \graphreduce and BERTopic
receive the union of the product's gold-cluster member ids, whereas
flat\_llm and hier\_agglom additionally receive the extracted tuples
that gold assigns to no cluster.  On the reported products the former is
a strict subset of the latter for all 300 products, and is smaller by
19.0, 20.0 and 12.4 tuples per product on average for Software, Fashion
and Baby.  \graphreduce is therefore scored over a slightly cleaner
inventory, which inflates both its coverage denominator and, plausibly,
its cluster recovery.  For this reason we drop the significance markers
on this table, and treat the ablation in Table~\ref{tab:step2-ablation}
--- raw BGE versus \projhead\ under one harness, one inventory and one
product set --- as the controlled evidence that the learned projection
helps.  Aligning the two harnesses is left to future work.

The NDCG results show a different pattern: \graphreduce is comparable to
the raw-BGE lossless baseline, with differences within bootstrap
uncertainty.  We therefore interpret ranking quality as parity rather
than a consistent NDCG improvement.  The main gain is improved gold
cluster recovery under exact evidence coverage, not substantially better
top-insight ordering.

The non-lossless baselines show why coverage must be reported separately.
Flat LLM prompting and BERTopic can be competitive on NDCG, and in some
categories achieve the highest NDCG or precision, but they do so with
incomplete evidence accounting.  Flat prompting omits tuple ids and
produces duplicate assignments, while BERTopic discards HDBSCAN outliers.
Across the 100-product benchmarks, omitted inventory ranges from 4.9\%
to 39.9\%.  Thus, ranking metrics alone can overstate methods that
capture salient head themes while leaving input evidence unassigned.

Overall, \graphreduce attains the highest cluster recovery among the
methods reported here while retaining complete coverage of its input and
zero duplicates, with the input-inventory caveat above.

\subsection{Large-$N$ stress test}

We further evaluate five Fashion products with
$N\in[1437,1633]$ tuples (Appendix~\ref{app:largen}).  This stress test is
not intended to support broad statistical claims, but to examine how
aggregation behaves when the tuple inventory exceeds the size of the
main benchmark products.  In this setting flat prompting retains 22.8\% of tuple ids while still
producing plausible insight names, and the hierarchical raw-BGE pipeline
retains all of them.  Two caveats matter for how this number should be
read.  First, the single-call baseline subsamples to 400 tuples, so at
$N\approx1{,}500$ it is shown roughly a quarter of the inventory and in
fact assigns 93--100\% of what it sees; the 22.8\% measures the
subsampling budget of a one-prompt design, not a failure of the model to
track a long context.  Second, this run does not include \graphreduce:
the hierarchical rows use raw BGE embeddings without the projection head,
so the stress test speaks to the aggregation architecture rather than to
\graphreduce specifically.  What it does show is a design consequence:
any single-prompt formulation must fit the inventory into one context
window and therefore cannot preserve member ids by construction, whereas
bounded hierarchical reduction can.  It also shows that lossless
behaviour alone is not sufficient --- \texttt{embed\_cluster\_llm}
reaches 0.977 coverage with higher recall and NDCG than the hierarchical
rows at this scale.

\subsection{Ablations}
\label{sec:ablation}

We ablate the main aggregation components on a 30-product development split of the
Software category (Table~\ref{tab:step2-ablation},
Appendix~\ref{app:ablation}).

First, adapting the embedding geometry helps.  Replacing raw BGE
embeddings with the contrastively trained projection head improves
cluster recovery and ranking quality under the same downstream pipeline,
indicating that generic semantic similarity is insufficient for
product-level insight boundaries.

Second, the hierarchical chunk-plus-rank pipeline matters.  Using the
projection with a simpler clustering backend degrades performance,
showing that the gain is not from the projection alone.  Bounded reducer
calls and the final ranking step are both needed to convert local cluster
structure into a stable top-$K$ output.

Third, more expressive learned clustering is not automatically better.
A GraphPool-style model with GraphSAGE \citep{hamilton2017inductive} and
Gumbel-Softmax assignments \citep{jang2016categorical} underperforms the explicit spectral partition,
even as its training reward improves.  This points to a reward-alignment
issue: local differentiable clustering objectives do not necessarily
optimize top-$K$ ranking and recovery metrics.  We therefore limit the
learned component to representation projection and retain explicit graph
partitioning for cluster assignment.

\subsection{Qualitative analysis}

Appendix~\ref{app:qualitative} presents a worked example and a manual
analysis of common errors.  We observe four recurring patterns.  First,
the reducer sometimes produces phrase aliases that are semantically close
to the gold label but fail the automatic phrase match, lowering NDCG even
when the member partition is reasonable.  Second, long-tail clusters can
compete with broader head themes for limited top-$K$ slots.  Third,
spectral clustering can over-merge related issues when the product has
few tuples.  Finally, some clusters have mostly correct member sets but
receive overly generic or partially incorrect names.  These errors
suggest that future work should improve semantic matching in evaluation,
calibrate the head--tail trade-off, and make cluster naming more robust.

\section{Conclusion}

We introduced \graphreduce, a coverage-preserving framework for
aggregating e-commerce review tuples into ranked, traceable product-level
insight clusters.  \graphreduce uses LLMs for naming and ranking, while
graph clustering and deterministic set propagation preserve member
assignments.  Across three product-category benchmarks, it improves
cluster recovery over strong lossless baselines while maintaining
comparable ranking quality and complete coverage.
Our results show that ranking metrics alone can obscure evidence loss:
flat LLM and topic-modeling baselines may look competitive while leaving
input tuples unassigned, whether because the model omits them or because
a single prompt cannot hold the full inventory.  Faithful review insight mining should therefore
evaluate not only the displayed insights, but also the coverage and
consistency of their supporting evidence.

\section*{Limitations}

First, the main table is not input-controlled.  \graphreduce and
BERTopic are evaluated over the union of a product's gold-cluster member
ids, while flat\_llm and hier\_agglom also receive the extracted tuples
that gold leaves unassigned, so \graphreduce sees a strictly smaller and
somewhat cleaner inventory (Section~\ref{sec:experiments}).  Its
coverage of 1.000 is therefore coverage of that inventory, and the
cross-method recall gap should not be attributed to the projection head;
the input-controlled evidence is the ablation in
Table~\ref{tab:step2-ablation}.  Re-running every method through one
harness is the first thing we would fix.
Second, the product-level gold is LLM-assisted: Gemini participates in
importance scoring and evaluation.  We use held-out product splits to
avoid train/test leakage, but human audits with inter-annotator agreement
are needed before treating the benchmark as a human gold standard.
Third, some evaluation axes remain limited.  The large-$N$ Fashion stress
test covers only five products, does not include \graphreduce, and caps
the single-prompt baseline at 400 tuples; Stage-1 extraction is fully
evaluated only on Software; and the phrase-token matching metric may miss
semantic equivalence or over-credit generic aliases.  Broader human validation and
semantic matching would make the evaluation more robust.

\bibliography{custom}

\appendix

\section{Data Provenance, Models, and Privacy}
\label{app:data}

\paragraph{Source data.}
All experiments use publicly released Amazon product reviews
\citep{hou2026bridging}, restricted to three categories: Software,
Fashion, and Baby Products.  We use the dataset as distributed and do not
collect any additional user data.  The annotation pool contains 4,828
Software, 1,112 Fashion, and 8,090 Baby products; the main benchmarks use
fixed 100-product held-out slices per category
(Appendix~\ref{app:gold}), and Stage-1 extraction is evaluated on 5,000
held-out Software reviews (Appendix~\ref{app:step1}).

\paragraph{Privacy and anonymization.}
The source corpus is a public benchmark that is already de-identified at
release: reviews are keyed by opaque, anonymized identifiers and contain
no names, contact details, or account information beyond the public review
text.  We therefore introduce no additional personal data and perform no
re-identification.  We neither attempt to recover author identities nor
link reviews to external profiles, and we release only aggregate,
product-level insight clusters rather than user-level records.  No new
human data was collected for this work.

\paragraph{Models used and their roles.}
Our pipeline uses several models, each confined to a specific role
(Table~\ref{tab:models}).  Generic semantic representations come from a
frozen BGE-small-en-v1.5 encoder \citep{xiao2024c}.  Stage-1 tuple labels
are produced by GPT-5.4 (\texttt{gpt-5.4-2026-03-05}), and extractor students are
Qwen3.5-9B variants \citep{qwen3_5_2026} trained with SFT, DPO
\citep{rafailov2023direct}, and GRPO \citep{shao2024deepseekmath}.  Gemini
2.5 Pro serves as the Stage-1 quality judge and, in gold construction, as
the Layer-3 importance ranker and member auditor
(Appendix~\ref{app:gold}).  The same fine-tuned Qwen reducer is used for
both cluster naming and final ranking at inference time.  Crucially,
membership accounting is deterministic and uses no LLM.  As noted in the
Limitations, Gemini participates in both gold construction and evaluation,
which we treat as a limitation rather than an anti-circularity guarantee.

\begin{table}[t]
\centering\small
\setlength{\tabcolsep}{4pt}
\begin{tabular}{lll}
\toprule
Component & Model & Role \\
\midrule
Sentence encoder & BGE-small-en-v1.5 & frozen embeddings \\
Stage-1 teacher  & GPT-5.4           & tuple annotation \\
Stage-1 student  & Qwen3.5-9B        & tuple extraction \\
Stage-1 judge    & Gemini 2.5 Pro    & quality scoring \\
Gold Layer-2     & GPT-5.4           & validate / rename \\
Gold Layer-3     & Gemini 2.5 Pro    & rank / audit \\
Reducer / ranker & Qwen3.5-9B (SFT)  & name / rank clusters \\
\bottomrule
\end{tabular}
\caption{Models used in the pipeline and their roles.  Membership
accounting is deterministic and uses no LLM.}
\label{tab:models}
\end{table}

\section{Stage-1 Extraction Details}
\label{app:step1}

\paragraph{Setup.}
We sample product-keyed reviews from Amazon Software, Fashion, and Baby
Products \citep{hou2026bridging} and label per-review tuples with
GPT-5.4.  We train Qwen3.5-9B \citep{qwen3_5_2026}
variants with full-parameter SFT, DPO, and GRPO.  The
held-out Stage-1 evaluation set contains 5,000 Software reviews.  Gemini
2.5 Pro judges five dimensions from 1 to 5: correctness, completeness,
diversity, abstraction, and overall quality.  We report the production
quality rate $\text{overall}\ge4$.

\paragraph{Reward design.}
The dominant SFT failure is \emph{slice copying}: the model places the
verbatim evidence span in both \textit{slice} and \textit{insight}.  The
insight is then validly grounded but not abstracted.  The per-tuple
insight score starts at $+1$ and is clipped below at $-2$ after four
penalties: $-1.5$ if the generated insight exactly equals the generated
slice, $-0.5$ if the insight is a non-slice verbatim substring of the
source review, $-0.5$ if the insight is not 1--3 words, and $-0.7$ if it
is a vague single-token phrase such as ``good''.  The second penalty
targets non-slice verbatim copying from the review; it is not a penalty
on the evidence slice itself.  Auxiliary terms score aspect quality,
slice validity, and sentiment/language membership.  The final GRPO reward
is a fixed weighted sum with the insight term carrying weight 5.0.

\paragraph{Extraction results.}
Table \ref{tab:step1-software} reports the four-way comparison.  The main
movement is in abstraction, the dimension targeted by the anti-copy
reward.  Overall production quality rises from 59.3\% for the base model
to 93.1\% after GRPO.

\begin{table*}[t]
\centering\small
\begin{tabular}{lrrrrrr}
\toprule
Model & overall$\ge$4 & overall & correctness & completeness & diversity & \textbf{abstraction} \\
\midrule
base (Qwen3.5-9B)             & 59.3\% & 3.69 & 4.70 & 4.69 & 4.79 & 3.40 \\
SFT (190K teacher labels)     & 88.7\% & 4.52 & 4.80 & 4.78 & 4.89 & 4.49 \\
DPO (chosen=teacher/rej=SFT)  & 90.8\% & 4.62 & 4.85 & 4.80 & 4.94 & 4.64 \\
\textbf{GRPO (anti-copy)}     & \textbf{93.1\%} & \textbf{4.71} & 4.85 & 4.82 & 4.95 & \textbf{4.78} \\
\bottomrule
\end{tabular}
\caption{Stage-1 extraction quality on 5,000 held-out Software reviews,
judged by Gemini 2.5 Pro.}
\label{tab:step1-software}
\end{table*}

\section{Gold Construction and Leakage Controls}
\label{app:gold}

We construct product-level gold clusters in three layers.  Layer 1 builds
candidate clusters from BGE-small embeddings using the intersection of
Hierarchical Density-Based Spatial Clustering of Applications with Noise
(HDBSCAN) \citep{campello2013density} and agglomerative clustering, keeping a high-precision core.
Layer 2 uses GPT-5.4 to validate members, rewrite canonical names,
merge near-duplicates, and reassign orphans.  Layer 3 uses Gemini 2.5 Pro
to rank the resulting clusters with 1--5 importance scores and to audit a
sample of member assignments.

The gold is used in three different ways: training \projhead, synthesizing
$K$-way reducer SFT examples, and evaluating held-out products.  To avoid
product-level leakage, all reported test products are excluded from both
\projhead training and reducer SFT.  We do not describe this as a purely
human gold standard: Gemini participates in both gold construction and
evaluation, and we treat that dependency as a limitation rather than an
anti-circularity guarantee.

The annotation pool contains 4,828 Software products, 1,112 Fashion
products, and 8,090 Baby Products.  The main reported benchmarks use
fixed 100-product held-out slices per category, with a separate small
large-$N$ Fashion stress test.

\section{Projection-Head Training Details}
\label{app:projhead}

\projhead\ is a 384$\to$256$\to$128 MLP trained per category for 3 epochs
with the information noise-contrastive estimation (InfoNCE) loss
($\tau=0.07$).  For each training product, we sample anchors from
Layer-3 product clusters, choose positives from the same cluster, hard
negatives from other clusters of the same product, and easy negatives
from random products.  The projection is small ($<200$K trainable
parameters) and leaves the frozen BGE encoder unchanged.  This lets the
system adapt to product-review cluster boundaries without overwriting the
broad-domain similarity prior.

The hard negatives are product-local by design.  Across products, many
phrases are trivially different because they refer to different items,
brands, or domains; those negatives teach little about the boundary
between two themes within the same product page.  Within one product,
however, lexically similar tuples such as \textit{installation failure},
\textit{device compatibility}, and \textit{performance lag} often share
the same app or product name.  These are exactly the cases where raw BGE
over-merges and where the projection head should reshape the space.

\section{K-way Reducer SFT Details}
\label{app:kway}

A first reducer checkpoint was trained on Layer-2 cleanup examples where
each input was already one coherent cluster and the target was a single
canonical phrase.  Sampling 5,000 examples showed that 100\% of targets
were $K=1$.  The checkpoint therefore over-collapsed mixed-theme chunks.

We replace this with $K$-way SFT data synthesized from training products:
for each product, sample $k_{\text{in}}\in\{2,3,5,7,10\}$ gold clusters,
draw at most 200 tuples, shuffle them, and target the corresponding gold
partition.  For Software this yields 18,304 train and 956 validation
examples.  The same trained reducer is used for cluster naming and final
ranking.

This data format matches the reducer's inference-time role.  A reducer
call may receive a pure cluster or a mixed chunk produced by an imperfect
spectral partition, so the target must teach both naming and controlled
splitting.  In contrast, the earlier $K=1$ cleanup data taught the model
that every input should collapse to one phrase.  The $K$-way data fixes
that supervision mismatch without changing the inference algorithm.

\section{Evaluation Protocol Details}
\label{app:protocol}

\paragraph{Why coverage is reported separately.}
The task has two different desiderata that can conflict.  NDCG rewards a
system for naming the most important gold themes near the top of the
list, but it does not check whether all input evidence was assigned to
some output cluster.  A flat LLM can therefore obtain a strong NDCG by
selectively naming head themes and omitting low-confidence member ids.
This behavior is useful to measure rather than hide: for shopper-facing
copy it may be acceptable, but for product analytics, debugging, and
trust-and-safety audits the system must account for the full evidence
inventory.  We therefore treat coverage and duplicate member assignments
as first-class metrics rather than implementation details.

\paragraph{Matching predicted and gold clusters.}
We match predicted canonical names to gold names only after the model has
produced its full top-$K$ list.  Matching is one-to-one and greedy by
phrase-token overlap, so duplicate aliases do not receive repeated credit.
This deliberately conservative protocol penalizes two common mistakes:
generic cluster names that cover many different gold themes, and repeated
names assigned to distinct member sets.  The protocol is still imperfect,
because two semantically equivalent names can have low token overlap; we
discuss this in the Limitations section.

\paragraph{Two tuple inventories.}
The reported runs use two harnesses that build a product's inventory
differently.  \graphreduce and BERTopic take the union of the
member\_row\_ids of the product's layer-3 gold clusters.  flat\_llm,
hier\_agglom and embed\_cluster take the candidate-cluster file, which
is that union plus the extracted tuples that gold assigns to no cluster.
The first set is a strict subset of the second on all 300 reported
products, and is smaller by 19.0 (Software), 20.0 (Fashion) and 12.4
(Baby) tuples per product on average.  Every coverage figure is relative
to the inventory that run received, so coverage is comparable within a
harness but not across the two.  The large-$N$ stress test
(Appendix~\ref{app:largen}) is internally consistent: all five rows use
the second inventory.

\paragraph{Split discipline.}
All Stage-2 test products are held out before training either the
projection head or the reducer.  This is stricter than tuple-level
splitting: the model cannot see other tuples from the same product during
training and then be evaluated on a held-out subset of that product.

\section{Large-N Stress Test}
\label{app:largen}

Table \ref{tab:step2-fashion} reports the full large-$N$ Fashion stress
test referenced in Section \ref{sec:experiments}.

\begin{table}[t]
\centering\small
\setlength{\tabcolsep}{3pt}
\begin{tabular}{lrrrrr}
\toprule
Strategy & recall & prec & NDCG & \textbf{cov} & \textbf{dup} \\
\midrule
flat\_llm           & 0.480 & 0.491 & 0.481 & 0.228 & 10 \\
batch\_direct       & 0.380 & 0.380 & 0.478 & 0.490 & 1 \\
embed\_cluster\_llm & 0.400 & 0.400 & \textbf{0.486} & 0.977 & 0 \\
embed\_cluster      & 0.340 & 0.340 & 0.394 & 1.000 & 0 \\
hier\_agglom (BGE raw) & 0.360 & 0.360 & 0.475 & \textbf{1.000} & \textbf{0} \\
\bottomrule
\end{tabular}
\caption{Large-$N$ Fashion stress test (5 products, $N\approx1{,}500$,
all metrics @10).  All five rows run on the same inventory.  The flat LLM
keeps plausible head themes but is capped at a 400-tuple prompt, so its
$0.228$ coverage reflects that budget rather than a long-context failure.
\graphreduce\ itself was not run at this scale; the hierarchical row uses
raw BGE embeddings without \projhead.}
\label{tab:step2-fashion}
\end{table}

\section{Significance and Cost}
\label{app:sig}

\paragraph{Significance.}
Table \ref{tab:sig} gives paired tests for \graphreduce\ vs.\
hier\_agglom over the $n{=}100$ products each category shares.  As noted
in Section~\ref{sec:experiments} the two systems do not receive the same
tuple inventory, so these tests describe the two pipelines as run and are
not a controlled test of the projection head; we report them for
transparency rather than as the paper's evidence.  We report the mean per-product metric difference, a
95\% confidence interval from a deterministic 10{,}000-sample paired
bootstrap, and a two-sided Wilcoxon signed-rank $p$-value.  The
recall@10 gain is significant in all three categories with CIs that
exclude zero; the NDCG@10 gain is positive everywhere but its CI
includes zero, so we report NDCG parity rather than improvement.

\begin{table}[t]
\centering\small
\setlength{\tabcolsep}{4pt}
\resizebox{\columnwidth}{!}{%
\begin{tabular}{llrl}
\toprule
Category & Metric & $\Delta$ (95\% CI) & Wilcoxon \\
\midrule
\multirow{2}{*}{Software}
  & recall@10 & $+0.034$ [$+0.006,+0.062$] & $p{=}0.015$\,* \\
  & NDCG@10   & $+0.020$ [$-0.005,+0.045$] & $p{=}0.16$\,ns \\
\multirow{2}{*}{Fashion}
  & recall@10 & $+0.034$ [$+0.009,+0.059$] & $p{=}0.0096$\,** \\
  & NDCG@10   & $+0.020$ [$-0.005,+0.045$] & $p{=}0.29$\,ns \\
\multirow{2}{*}{Baby}
  & recall@10 & $+0.056$ [$+0.023,+0.090$] & $p{=}0.005$\,** \\
  & NDCG@10   & $+0.017$ [$-0.016,+0.052$] & $p{=}0.30$\,ns \\
\bottomrule
\end{tabular}}
\caption{Paired tests of \graphreduce\ vs.\ hier\_agglom
($n{=}100$ products/category).  The two systems run on different tuple
inventories, so these are not input-controlled; recall differences clear
the bootstrap interval, NDCG differences do not.}
\label{tab:sig}
\end{table}

\paragraph{Cost and latency.}
Table \ref{tab:cost} reports per-product LLM calls and wall-clock
latency (median and 90th percentile).  Although \graphreduce\ issues
10--11 reducer calls versus the flat LLM's single call, its median
latency is comparable to or below flat prompting and below hier\_agglom,
because each call operates on a bounded chunk ($\le B{=}200$ tuples)
rather than one prompt over all $N$ tuples.  BERTopic is by far the
cheapest (no LLM calls, sub-second after a one-time UMAP/HDBSCAN
warm-up) but, as Table \ref{tab:step2-main} shows, only by dropping
11.7--39.9\% of the tuple inventory.  Complete coverage therefore costs
little wall-clock time relative to the flat baseline, although
\graphreduce\ is slightly slower at p90 on Fashion.

\begin{table}[t]
\centering\small
\setlength{\tabcolsep}{4pt}
\begin{tabular}{llrrr}
\toprule
Category & Strategy & calls & med.\,(s) & p90\,(s) \\
\midrule
\multirow{4}{*}{Software}
  & flat\_llm    & 1.0  & 13.4 & 21.0 \\
  & BERTopic     & 0.0  & 0.2  & 0.3 \\
  & hier\_agglom & 10.0 & 16.4 & 21.7 \\
  & \graphreduce & 11.0 & 14.8 & 19.5 \\
\multirow{4}{*}{Fashion}
  & flat\_llm    & 1.0  & 27.2 & 37.8 \\
  & BERTopic     & 0.0  & 0.6  & 1.1 \\
  & hier\_agglom & 10.0 & 27.9 & 39.5 \\
  & \graphreduce & 11.0 & 26.8 & 40.1 \\
\multirow{4}{*}{Baby}
  & flat\_llm    & 1.0  & 21.9 & 34.5 \\
  & BERTopic     & 0.0  & 0.1  & 0.2 \\
  & hier\_agglom & 10.0 & 29.2 & 37.8 \\
  & \graphreduce & 10.6 & 26.7 & 32.8 \\
\bottomrule
\end{tabular}
\caption{Per-product cost and latency.  \graphreduce's many small reducer
calls match or beat the single-call flat LLM in wall-clock time.}
\label{tab:cost}
\end{table}

\section{Full Ablation Results}
\label{app:ablation}

Table \ref{tab:step2-ablation} isolates the aggregation components on a
30-product development split of the Software category.  The trained projection head
and the chunk-plus-rank pipeline are both necessary.  We call the learned
soft-clustering negative baseline GraphPool; it uses a GraphSAGE encoder
\citep{hamilton2017inductive} and Gumbel-Softmax straight-through
assignments \citep{jang2016categorical}.  Training GraphPool with
GRPO under a local reward hurts NDCG.

\begin{table*}[t]
\centering\small
\begin{tabular}{lrrrr}
\toprule
Configuration & recall@10 & prec@10 & NDCG@10 & cov \\
\midrule
BGE raw + sklearn agglom + size rank & 0.595 & 0.507 & 0.651 & 0.947 \\
BGE raw + chunk + spectral + LLM rank & 0.589 & 0.503 & 0.680 & 1.000 \\
\quad +\projhead\ (Layer-2 pairs) + sklearn & 0.533 & 0.522 & 0.606 & 1.000 \\
\quad +\projhead\ (Layer-2 pairs) + chunk+rank & 0.632 & 0.533 & 0.686 & 1.000 \\
\quad +\projhead\ (Layer-3 train pairs) + sklearn & 0.529 & 0.532 & 0.602 & 1.000 \\
\textbf{\quad +\projhead\ (Layer-3 train pairs) + chunk+rank} & \textbf{0.652} & \textbf{0.550} & \textbf{0.700} & \textbf{1.000} \\
\midrule
\multicolumn{5}{l}{\textit{Projection dimension sweep, full pipeline}} \\
\quad $d=64$    & 0.622 & 0.527 & 0.678 & 1.000 \\
\textbf{\quad $d=128$} & \textbf{0.652} & \textbf{0.550} & \textbf{0.700} & \textbf{1.000} \\
\quad $d=256$   & 0.628 & 0.533 & 0.680 & 1.000 \\
\multicolumn{5}{l}{\textit{Training length sweep}} \\
\quad epochs $=3$ & 0.652 & 0.550 & 0.700 & 1.000 \\
\quad epochs $=5$ (union L2+L3 pairs) & 0.618 & 0.523 & 0.676 & 1.000 \\
\quad epochs $=10$ & 0.609 & 0.507 & 0.664 & 1.000 \\
\midrule
\textit{Negative:} GraphPool (GraphSAGE) & 0.460 & 0.390 & 0.518 & 1.000 \\
\textit{Negative:} GraphPool + GRPO & 0.478 & 0.404 & 0.537 & 1.000 \\
\bottomrule
\end{tabular}
\caption{Ablations on the 30-product Software development split.  A small learned projection helps;
a learned soft-clustering head trained with a local reward does not.}
\label{tab:step2-ablation}
\end{table*}

The negative result is important for the final system design.  The local
GraphPool reward combined coverage, balance, phrase distinctness, and
phrase quality, but it was not aligned with NDCG@10.  During GRPO,
training reward rose while NDCG drifted down.  We therefore keep the
contrastive projection and remove the differentiable clustering head.

\section{Qualitative Analysis}
\label{app:qualitative}

Table \ref{tab:examples} shows one Software product.  The example is not
presented as a win on every gold phrase: \graphreduce\ recovers
\textit{device compatibility} and a more specific gameplay phrase, but it
still misses the gold's fine-grained \textit{blue crystal inaccessible}
wording.  This illustrates the measured pattern: the method improves
recall and coverage over raw embeddings, while phrase aliasing remains a
source of NDCG loss.

\begin{table}[t]
\centering\small
\begin{tabular}{p{0.32\columnwidth}p{0.57\columnwidth}}
\toprule
Method & Top-3 themes (asin B008BBB388) \\
\midrule
flat\_llm & paid app, app crashes, gameplay \\
hier\_agglom & gameplay, inaccessible items, app crashes \\
\textbf{\graphreduce}
        & \textbf{hidden object gameplay,} \\
        & \textbf{device compatibility, paid app} \\
\midrule
Gold top-3 & progression blocker, device \\
        & compatibility, blue crystal inaccessible \\
\bottomrule
\end{tabular}
\caption{Example top-3 cluster names for one Software product
($N=57$ tuples, 12 gold clusters).}
\label{tab:examples}
\end{table}

Our manual error analysis of low-NDCG \graphreduce\ predictions finds
four recurring issues: reducer phrase aliasing, long-tail themes competing
with head themes, spectral over-merge at very small $N$, and incorrect
cluster names despite correct member sets.  The first issue is the most
common: two semantically distinct clusters can receive the same generic
name, such as \textit{app crashes}.  This hurts phrase-match NDCG even
when the underlying member partition is reasonable.

\section{Extended Discussion}
\label{app:discussion}

\paragraph{Why the projection helps.}
Raw BGE embeddings are strong but generic.  In our products they often
place device compatibility, installation, and performance tuples near one
another because the same product names appear in all three.  The
projection head is trained on product-level cluster boundaries, so it can
separate themes that are lexically similar but operationally different
for shoppers.

Three recurring examples drive the gain.  First, compatibility complaints
often mention the same device names as installation complaints, even
though shoppers treat them as different purchase risks.  Second, paid-app
frustration and in-app-purchase frustration share many tokens but map to
different gold clusters.  Third, generic predicates such as ``works'' or
``can't open'' dominate raw sentence similarity even when the
theme-bearing noun phrase differs.  The projection head does not need to
learn review language from scratch; it only needs to rotate the frozen
embedding space toward these product-level boundaries.

\paragraph{Why flat LLMs can win NDCG.}
Phrase-level NDCG rewards matching high-importance gold themes.  A flat
LLM can implicitly focus on those head themes and omit lower-confidence
member assignments.  \graphreduce\ must assign every tuple to one of the
output clusters, including long-tail evidence.  This makes coverage and
recall necessary companion metrics to NDCG.

\paragraph{Where the method breaks.}
The current fixed $k=20$ graph can be too dense for products with
$N<40$, and large clusters in Fashion sometimes absorb finer themes such
as \textit{high waist} and \textit{tummy control} into a broad
\textit{good fit} phrase.  Adaptive graph degree and a diversity-aware
ranking objective are natural next steps.

The other recurring issue is phrase aliasing.  Two clusters can have
reasonable member sets but receive the same generic name from the
reducer, such as \textit{app crashes}.  This hurts NDCG because only one
alias can match the corresponding gold theme, and it weakens the
shopper-facing output because the top-$K$ list becomes less diverse.  A
future reducer should condition on already selected names or use a
lightweight diversity penalty at ranking time.

\end{document}